\documentclass[%
 reprint,
 superscriptaddress, 
 amsmath,amssymb,
 aps,
 pra,
]{revtex4-2}
\usepackage[margin=28mm]{geometry}
\usepackage{amsmath,amssymb,amsthm,bm,booktabs,graphicx}
\usepackage[colorlinks=true,linkcolor=blue,citecolor=blue,urlcolor=blue]{hyperref}
\usepackage{lmodern}
\usepackage{microtype}
\newcommand{\Tr}{\mathrm{Tr}}
\newcommand{\MW}{Q_{\mathrm{MW}}}
\newcommand{\Fied}{\lambda_2}
\newcommand{\FiedN}{\widetilde{\lambda}_2}
\newcommand{\CSL}{\mathcal{R}}
\newcommand{\ket}[1]{|#1\rangle}

\newcommand{\ketbra}[2]{|#1\rangle\!\langle#2|}
\newcommand{\calG}{\mathcal{G}}

\newcommand{\Id}{\mathbb{I}}
\usepackage{xcolor}
\usepackage{soul}

\usepackage{float}
\hypersetup{
    colorlinks=true,
    linkcolor=blue,
    filecolor=magenta,      
    urlcolor=teal,
    anchorcolor = black
    }

\newtheorem{proposition}{Proposition}

\date{}
\begin{document}
\title{Multipartite entanglement generation with frozen language models\\[4pt]\large A spectral objective for quantum circuit search}
\author{Adriano Macarone-Palmieri\\[3pt]\small Independent Researcher}

\date{\today}
\begin{abstract}
How strongly is each pair of qubits entangled with the rest of a
register? For a pure state, the answer can vary from pair to pair even
when every individual qubit is maximally mixed. We use this variation
to guide circuit search. We weight each edge of a graph by the linear
entropy of the corresponding two-qubit state and combine the graph's
algebraic connectivity with the Meyer--Wallach measure. For pure states
of at least three qubits, we prove that the normalized connectivity
vanishes exactly for fully separable states and reaches one exactly for
2-uniform states. A frozen language model revises earlier circuits
using feedback from a state-vector simulator. In two settings with
20 qubits, 35 gates and 45 proposals per run, all 80 retained circuits
scored above 0.9. None of 100 simulated annealing runs reached 0.9
at the same evaluation budget. In 32 of the 80 circuits, all 190
two-qubit purities lay within $10^{-3}$ of their minimum of $1/4$.
We also bound the error in estimating the score from randomized
single-qubit measurements.
\end{abstract}
\maketitle
\section{Introduction}

Suppose we prepare ten independent Bell pairs and keep only two of
the twenty qubits. If we keep both members of one pair, their joint
state is pure. If we keep one member of each of two different pairs,
their joint state is maximally mixed. The entanglement entropy of the
two retained qubits relative to the other eighteen thus ranges from
zero to two bits, depending on which qubits we choose.

Now prepare a twenty-qubit Greenberger--Horne--Zeilinger (GHZ)
state. Every choice of two qubits gives the same reduced state, an
equal mixture of $\ket{00}$ and $\ket{11}$. Its entropy is one bit.
Yet the two preparations agree on every single-qubit measurement.
Both maximize the Meyer--Wallach measure~\cite{Meyer2002,brennen},
which depends only on the single-qubit purities.

The distinction between local mixedness and multipartite structure
is central to entanglement classification and
quantification~\cite{multipartite-entanglement,structure-multidim-entanglement-PRL,Multipartite-entanglement-PRA}.
It also affects circuit design. For example, one can optimize the parameters
of a fixed quantum transformer architecture under noise and assess the
entanglement of its output separately~\cite{Q-transformer-entanglement}.
Here the gate sequence itself is a search variable. In earlier work, a language model revised gate sequences
using a one-step memory and the Meyer--Wallach score~\cite{llm-adri2026}.
Once every single-qubit marginal is maximally mixed, that score gives
the model no further incentive to change the circuit. Here we ask
whether a short circuit can also bring \emph{every} two-qubit marginal
close to the maximally mixed state.

One way to score a candidate is to average the linear entropies of
its two-qubit marginals. The average gives equal weight to all pairs
and discards their arrangement. We retain the qubit labels by treating
the entropies as edge weights. The second eigenvalue of the graph
Laplacian then gives a score sensitive to groups of qubits joined by
weak edges. We derive its relation to the average and identify the
states at both ends of its range.

Generative approaches to quantum circuit design include training a
model to propose circuits for ground-state preparation~\cite{llm-gqe}.
Our approach is closer to FunSearch, which couples a pretrained language
model to an external evaluator~\cite{romera2024mathematical}. With a
fixed inference budget, one must decide how many attempts to spend on
revising earlier proposals and how many to devote to exploring
alternatives~\cite{snell2025scaling}.

Formal theorem proving illustrates how external information can guide
a revision~\cite{Ai-theorem-proving}. In Lean~\cite{Lean-Glickman2026},
a prover can retrieve relevant premises~\cite{AI-theorem-proving-4},
use intermediate proof states to guide search~\cite{AI-theorem-proving-2},
or revise a proof in response to compiler diagnostics~\cite{AI-theorem-proving-3}.
In circuit search the simulator supplies a continuous score describing
the output state. The model revises one previously evaluated circuit at a time.
We keep a record of which revisions led to high scores, so the search
can return to an earlier circuit even after several unsuccessful
edits. We test this procedure on 20 qubits and compare it with
simulated annealing~\cite{SimulatedAnnealing-Science1983,SimulatedAnnelaing-Henderson2003} at a fixed number of circuit evaluations.

\section{From reduced states to a circuit objective}
\subsection{One- and two-qubit purities}

A circuit $U=g_L\cdots g_1$ applies $L$ gates from an alphabet $\calG$
to $\ket{0}^{\otimes n}$. For the resulting pure state $\ket\psi$,
write $\rho_A=\Tr_{\bar A}\ketbra{\psi}{\psi}$ for the state of a subset
$A$ of the qubits. The Meyer--Wallach measure takes the form~\cite{Meyer2002,brennen}
\begin{equation}
  \MW(\psi)=2\Big(1-\frac1n\sum_{k=1}^n\Tr\rho_k^2\Big)\in[0,1].
  \label{eq:mw}
\end{equation}

It reaches one precisely when every single-qubit state is $\Id_2/2$.
To retain information about pairs, we define a symmetric matrix with
zero diagonal and off-diagonal entries
\begin{equation}
 E_{ij}=1-\Tr\rho_{ij}^2,\qquad i\ne j.
 \label{eq:pairwise_ces}
\end{equation}
For a pure register, $E_{ij}$ is the linear entropy across the cut
$\{i,j\}\,|\,\overline{\{i,j\}}$. Bell partners have $E_{ij}=0$
because the pair factors from the rest. At the other extreme,
$E_{ij}=3/4$ implies $\rho_{ij}=\Id_4/4$. The pair is then maximally
entangled with its complement, while the two qubits themselves have
zero mutual information.

The entries of $E$ resolve the two-qubit contribution to concentratable
entanglement~\cite{beckey2021,ConcentrableEntanglement}. Methods for
computing concentratable entanglement have also been developed for
graph states~\cite{ConcentrableEntanglement-graphstate}. We call $E$ the pairwise CES matrix.
Its mean over distinct pairs is
\begin{equation}
  \bar Q_2=\frac{2}{n(n-1)}\sum_{i<j}E_{ij}.
  \label{eq:qbar2}
\end{equation}
Permuting the weights among the edges leaves $\bar Q_2$ unchanged.
To see how their arrangement enters the score, we consider the
Laplacian of the weighted graph.

\subsection{Algebraic connectivity}
\label{sec:fiedler}
Spectral methods can reveal structure in a weighted graph~\cite{Laplacian1}.
For example, Fertitta et al.\ used the Fiedler vector of a mutual-information
graph to order orbitals in density matrix renormalization group
calculations~\cite{fertitta2014}. In our case, the weights describe entanglement
across pair-versus-rest cuts. We use the associated eigenvalue as an
optimization objective, following work on maximizing algebraic
connectivity~\cite{Laplacian2}.

Let $D$ be diagonal with $D_{ii}=\sum_j E_{ij}$. The graph Laplacian
$\mathcal L$ satisfies
\begin{equation}
  \mathcal{L}=D-E,\qquad
  x^{\mathsf T}\mathcal{L}x=\sum_{i<j}E_{ij}(x_i-x_j)^2\ge 0.
  \label{eq:laplacian}
\end{equation}

The constant vector is a zero mode. The Fiedler value~\cite{fiedler1973}
is the second eigenvalue in ascending order, counting multiplicities.
Equivalently,
\begin{equation}
 \Fied=\min_{x\perp\mathbf 1,\ \|x\|_2=1}
       \sum_{i<j} E_{ij}(x_i-x_j)^2 .
\end{equation}
A vector that takes different constant values on two groups of qubits
contributes only through edges crossing the partition. A group with
weak edges to its complement can therefore lower $\Fied$ even when
the mean edge weight is high.

\begin{proposition}\label{prop:zero}
For $n\ge3$, $\Fied=0$ if and only if $\ket\psi$ is a fully separable state.
\end{proposition}

\begin{proof}
If $\ket\psi$ is a fully separable state, every $\rho_{ij}$ is pure, so $E=0$ and
$\Fied=0$. Conversely, $\Fied=0$ means the graph is disconnected: there is
a partition $S\cup\bar S$ of the qubits with $E_{ij}=0$ for all $i\in S$,
$j\in\bar S$. Since $n\ge3$ we may assume $|\bar S|\ge2$. Take $i\in S$ and
distinct $j,j'\in\bar S$. Because $\rho_{ij}$ is pure,
$\rho_{ijj'}=\rho_{ij}\otimes\rho_{j'}$, hence $\rho_{ij'}=\rho_i\otimes\rho_{j'}$.
This marginal is also pure, so $\rho_i$ and $\rho_{j'}$ are pure. Every
qubit in $S$ and in $\bar S$ arises this way, so all single-qubit marginals
are pure and $\ket\psi$ is a fully separable state.
\end{proof}

At the upper endpoint, the connection to the mean pair entropy follows
from the trace of the Laplacian. Write the ordered eigenvalues as
$0=\lambda_1\le\lambda_2\le\cdots\le\lambda_n$. Since each edge
contributes to two vertex degrees,
\begin{equation}
 \frac{1}{n-1}\sum_{k=2}^n\lambda_k
 =\frac{\Tr\mathcal L}{n-1}
 =\frac{2}{n-1}\sum_{i<j}E_{ij}=n\bar Q_2 .
 \label{eq:trace}
\end{equation}
Thus $\bar Q_2$ fixes the average of these $n-1$ eigenvalues, whereas
the search uses their minimum.

\begin{proposition}\label{prop:max}
For a pure state, $\Fied\le n\bar Q_2\le 3n/4$. The equality
$\Fied=3n/4$ holds if and only if the state is 2-uniform, meaning
that $\rho_{ij}=\Id_4/4$ for every pair.
\end{proposition}
\begin{proof}
The smallest term $\lambda_2$ cannot exceed the average in
Eq.~\eqref{eq:trace}, and each edge weight is at most $3/4$.
Attaining $3n/4$ therefore requires every edge to have weight $3/4$.
Conversely, if all pairs are maximally mixed,
$\mathcal L=\tfrac34(n\Id-J)$, where $J$ is the all-ones matrix.
On the subspace orthogonal to the constant vector, this matrix acts
as multiplication by $3n/4$.
\end{proof}

We therefore set $\FiedN=4\Fied/(3n)$. This normalization gives an
upper bound of one even at register sizes for which a 2-uniform
state does not exist. The equality condition also connects the
objective to quantum codes~\cite{scott2024}. For a 2-uniform state,
every nonidentity Pauli operator supported on at most two qubits
has zero expectation value. This is the purity condition for a
one-dimensional code of distance at least three.

\subsection{Combining the two terms}
\label{sec:csl}
We call the weighted score the connectivity-spread-level (CSL) objective,
\begin{equation}
  \CSL_\alpha(\psi)=\alpha\,\MW(\psi)+(1-\alpha)\,\FiedN(\psi),
  \qquad\alpha\in[0,1],
  \label{eq:csl}
\end{equation}
and seek a gate sequence maximizing $\CSL_\alpha(U\ket0^{\otimes n})$.
The weight $\alpha$ controls the relative importance of single-qubit
mixedness. For any $\alpha<1$, a 2-uniform state, when attainable,
maximizes both terms. Varying $\alpha$ alone therefore does not select
an intermediate target score.

Table~\ref{tab:reference} lists the metrics of four reference states. For
a product of $n/2$ Bell pairs, partner pairs have $E_{ij}=0$ and all other
pairs have $E_{ij}=3/4$. The graph is the complete graph minus a perfect
matching, whose Laplacian spectrum is
$\{0,\tfrac34(n-2),\tfrac34n\}$, giving $\FiedN=(n-2)/n$. For the GHZ state
every $\rho_{ij}=\tfrac12(\ketbra{00}{00}+\ketbra{11}{11})$, so
$E_{ij}=1/2$ for all pairs and $\FiedN=2/3$.

\begin{table}[t]
\centering
\caption{Metrics of reference states for $n=20$
and $\alpha=0.5$.}
\label{tab:reference}

\small
\setlength{\tabcolsep}{2pt}
\renewcommand{\arraystretch}{1.15}

\begin{tabular*}{\columnwidth}
{@{\extracolsep{\fill}}lcccc@{}}
\toprule
State & $\MW$ & $\FiedN$ &
$\bar Q_2$ & $\CSL_{1/2}$ \\
\midrule
Product           & 0 & 0     & 0     & 0     \\
GHZ               & 1 & $2/3$ & 0.500 & 0.833 \\
Bell-pair product & 1 & 0.900 & 0.711 & 0.950 \\
2-uniform         & 1 & 1     & 0.750 & 1     \\
\bottomrule
\end{tabular*}
\end{table}

The Bell-pair example illustrates a limitation. Each row has only one
zero off the diagonal, so $\CSL_{1/2}=1-1/n$ approaches one even though
the register factors into independent pairs. Even exact 2-uniformity
does not certify genuine $n$-partite entanglement. Take a tensor product
of two 2-uniform states. Pairs within either factor remain maximally
mixed, and pairs crossing the partition have state
$(\Id_2/2)\otimes(\Id_2/2)$. The product thus attains the maximum score
despite being separable across that partition. Throughout this work,
connectivity refers to the graph of pair entropies.

\section{Circuit search at test time}

Write $R(s)$ for the score in Eq.~\eqref{eq:csl} of the state
prepared by circuit $s$. Two decisions enter each iteration. A selection
rule chooses a circuit from memory. A frozen language model then
proposes a revision of its gate list. The simulator scores the resulting
state, and that evaluation changes both the selection scores in memory
and the feedback in the next prompt. The model weights remain fixed
throughout this process~\cite{dynamiccheatsheet-2026}.

\subsection{Selecting a parent from memory}

We store each evaluated circuit with a link to its parent, the circuit
the generator was asked to revise. An entry has two reward values.
Its own reward $R(s)$ stays fixed. Its best recorded reward
$R_t^{\max}(s)$ starts at $R(s)$ and includes all descendants evaluated
before step $t$. A circuit that scored poorly can therefore remain
worth revisiting if one of its revisions led to a good solution.

We select a parent $s_t$ using a variant of the PUCT selection
rule for tree search~\cite{rosin2011,silver2017}. The rank-based prior
and maximum-reward criterion follow TTT-Discover~\cite{Discover-test-time}.
We apply them to circuit selection with a frozen generator and count
direct selections of each parent. We compare all
stored entries at once,
\begin{equation}
 s_t\in\arg\max_{s\in\mathcal B_t}\left[
 R_t^{\max}(s)+c_{\rm puct}\,\pi_t(s)
 \frac{\sqrt{1+T_t}}{1+n_t(s)}\right].
 \label{eq:puct}
\end{equation}
Here $\mathcal B_t$ is the current memory, $n_t(s)$ counts previous
selections of $s$, and $T_t=\sum_s n_t(s)$. We rank the $N$ entries
by their own rewards and divide the rank by $N$, assigning the best
entry $\pi_t(s)=1$. Among entries with the same best descendant
reward, the bonus favors a higher rank and fewer previous selections.

\subsection{Generating and evaluating a revision}

The prompt contains the gate list of $s_t$, its values of $\MW$,
$\bar Q_2$, $\FiedN$ and $\CSL_\alpha$, a summary of $E$, and feedback
from the previous iteration when available. We validate the proposed
circuit $u_t$ against the gate alphabet and length constraint, simulate
its output, and compute $R(u_t)$ from its one- and two-qubit marginals.

We store $u_t$ as a child of $s_t$ and propagate its reward up the
parent links. Each ancestor $a$ retains the larger of its previous
$R_t^{\max}(a)$ and $R(u_t)$. For the prompt, we compare the new
circuit directly with the parent that produced it,
\begin{equation}
 \Delta_t=R(u_t)-R(s_t),\qquad
 f_t=\frac{\beta_0\,\Delta_t}{1-R_t^\star+0.01},
 \label{eq:feedback}
\end{equation}
where $R_t^\star$ is the best reward seen through this evaluation.
The next prompt reports $f_t$. A positive change prompts a variation
of the current topology. Otherwise the generator is asked to try a
different architecture. The scaling amplifies small changes as the
best score approaches one.

The two updates serve different purposes. A proposal can improve on
its parent without beating an earlier descendant. In that case the
prompt reports a positive change while the parent's best recorded
reward stays fixed. Equation~\eqref{eq:puct} may select a different
parent for the next step.

\subsection{Optional circuit analysis}

Work on knowledge graphs studies how structured information can
support reasoning~\cite{knowledgeGraph-forAI,knowledgGraph-forAI-2}.
Our circuit representation has a different purpose. It summarizes
gate structure for an optional second language model. This
analyzer receives the entanglement metrics and a summary of the
ZX diagram built with PyZX from the Hadamard and CNOT gates
only~\cite{coecke2011,kissinger2020pyzx}. The summary counts $Z$ and
$X$ spiders, boundary vertices, edges and non-Clifford phases. The
analyzer suggests an edit for the next prompt. The simulator always
scores the full circuit, including rotations.

Two details affect how we interpret the prompts. First, the original
summary assigned labels such as \emph{isolated}, \emph{Bell-paired} and
\emph{multipartite} by thresholding entries of $E$. These labels were
heuristics. A vanishing edge, for example, cannot distinguish a Bell
pair from two independent pure qubits. Second, the available logs do
not record individual analyzer calls. The experiments therefore do
not establish how much the second model contributed to the results.

\section{Numerical experiments}
\label{sec:results}
\subsection{Protocol}

We searched for circuits of exactly 35 gates on 20 qubits, using
Hadamard, CNOT and $R_Y(\theta)$ gates. We fixed $\alpha=1/2$,
$c_{\mathrm{puct}}=1$ and $\beta_0=5$. Table~\ref{tab:settings}
lists the two choices of rotation angles and proposal model. Since
both changed together, the comparison between settings cannot
isolate the effect of the angles.
\begin{table}[t]
\centering
\caption{Search settings. Allowed $R_Y$ rotation angles
are expressed in radians. The first angle in set B
approximates $\pi$.}
\label{tab:settings}

\small
\setlength{\tabcolsep}{2pt}
\renewcommand{\arraystretch}{1.15}

\begin{tabular*}{\columnwidth}
{@{\extracolsep{\fill}}lcc@{}}
\toprule
Parameter & Set A & Set B \\
\midrule
Generator & Claude Opus 4.8 & Claude Opus 4.7 \\
Seeds & 40 & 41 \\
\addlinespace
$\theta_1$ & $0.872665$ & $3.14159$ \\
$\theta_2$ & $0.176794$ & $1.76794$ \\
$\theta_3$ & $0.436332$ & $0.872665$ \\
\bottomrule
\end{tabular*}
\end{table}

We drew a random initial circuit for each seed. If its Meyer--Wallach
value fell outside the open interval $(0.2,0.4)$, we increased the
seed by seven and drew again until the circuit met the condition.
We evaluated the initial circuit and placed it in the replay buffer.
The search then ran in three stages of 15 proposals each. The second
and third stages started from the best circuit of the preceding stage.
We recorded the highest-scoring circuit across all three stages.
One of the 40 runs in set A had no stored best circuit. We exclude
that run from the final-circuit analysis and retain it in the analysis
of proposal histories.

For comparison, we ran simulated annealing (SA) with 50 seeds per
setting, using the same gate alphabet, initialization criterion and
objective. Each run used 45 candidate evaluations in three reheating
phases, with initial temperature $0.08$ and geometric cooling factor
$0.97$. This comparison matches the number of proposals after
initialization. It does not match wall-clock time, language-model
inference costs or the number of draws required for initialization.

\subsection{Best circuits}

Every one of the 80 retained circuits exceeded the 20-qubit Bell-pair
reference in both $\FiedN$ and $\bar Q_2$ (Table~\ref{tab:results}).
Even the smallest observed $\FiedN$ was 0.941, compared with 0.900
for ten Bell pairs. None of the retained states contained a pure
two-qubit marginal.

\begin{table}[t]
\centering
\caption{Best circuit per run. Ranges give observed
minima and maxima. A pair qualifies if
$E_{ij}>0.749$. Simulated annealing used
50 runs per set.}
\label{tab:results}

\small
\setlength{\tabcolsep}{2pt}
\renewcommand{\arraystretch}{1.15}

\begin{tabular*}{\columnwidth}
{@{\extracolsep{\fill}}lcc@{}}
\toprule
Metric & Set A & Set B \\
\midrule

\multicolumn{3}{@{}l}{\textit{Frozen LLM}} \\
Retained circuits & 39 & 41 \\
$\MW$
    & $0.995$--$1.000$ & $0.994$--$1.000$ \\
$\FiedN$
    & $0.941$--$1.000$ & $0.966$--$1.000$ \\
$\bar Q_2$
    & $0.731$--$0.750$ & $0.739$--$0.750$ \\
Qualifying pairs per circuit
    & 110--190 & 131--190 \\
All 190 pairs qualify
    & 12/39 & 20/41 \\
Circuits without $R_Y$
    & 7/39 & 8/41 \\
$\CSL_{1/2}\geq 0.9$
    & 39/39 & 41/41 \\

\midrule

\multicolumn{3}{@{}l}{\textit{Simulated annealing}} \\
Mean best $\CSL_{1/2}$
    & 0.358 & 0.410 \\
Mean $\MW$ of best circuits
    & 0.429 & 0.492 \\
$\CSL_{1/2}\geq 0.9$
    & 0/50 & 0/50 \\

\bottomrule
\end{tabular*}
\end{table}

We recomputed all 190 marginal purities from each retained state
vector. The squared Hilbert--Schmidt distance from the maximally
mixed two-qubit state is
\begin{equation}
 \left\|\rho_{ij}-\Id_4/4\right\|_{\rm HS}^2
 =\Tr\rho_{ij}^2-\tfrac14=\tfrac34-E_{ij}.
\end{equation}
Thus the condition $E_{ij}>0.749$ bounds this squared distance by
$10^{-3}$. It held simultaneously for all pairs in 12 of 39 circuits
in A and 20 of 41 in B. This tolerance quantifies proximity to
2-uniformity. Exact equality would require a separate check, even
for values that round to 1.000 in Table~\ref{tab:results}.

\begin{figure}[p]
\centering
\includegraphics[width=\linewidth]{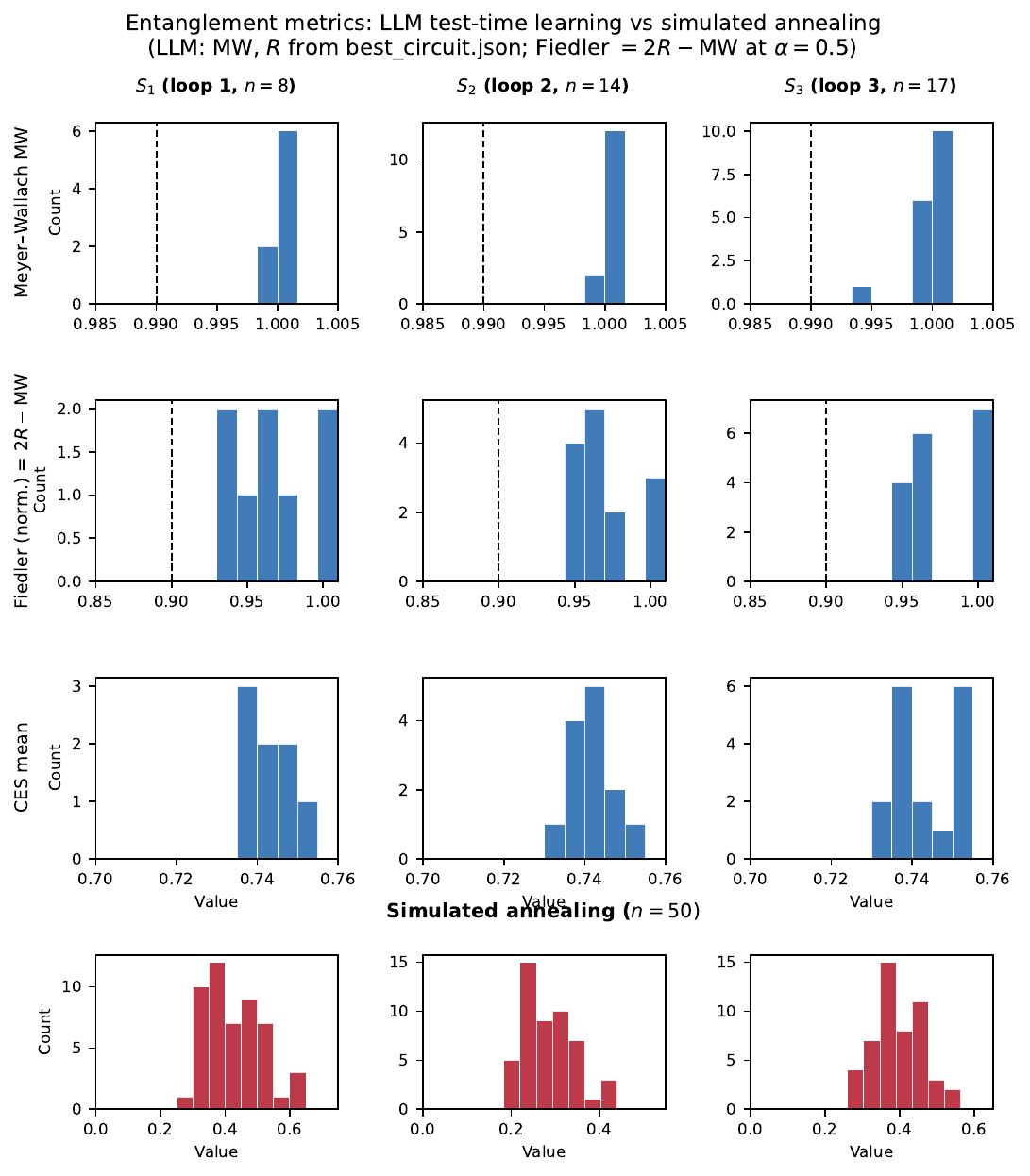}
\caption{Best circuits for set A. The first three rows show
$\MW$, $\FiedN$ and the mean pair entropy, respectively. Columns
group runs by the stage in which the best circuit first appeared
(8, 14 and 17 runs). For the language-model runs,
$\FiedN=2\CSL_{1/2}-\MW$ follows from the stored scores.
Dashed lines mark $\MW=0.99$ and $\FiedN=0.90$. The bottom row
shows the same three metrics from left to right for 50 simulated
annealing runs. Note the different horizontal scales.}
\label{fig:setA}
\end{figure}

\begin{figure}[p]
\centering
\includegraphics[width=\linewidth]{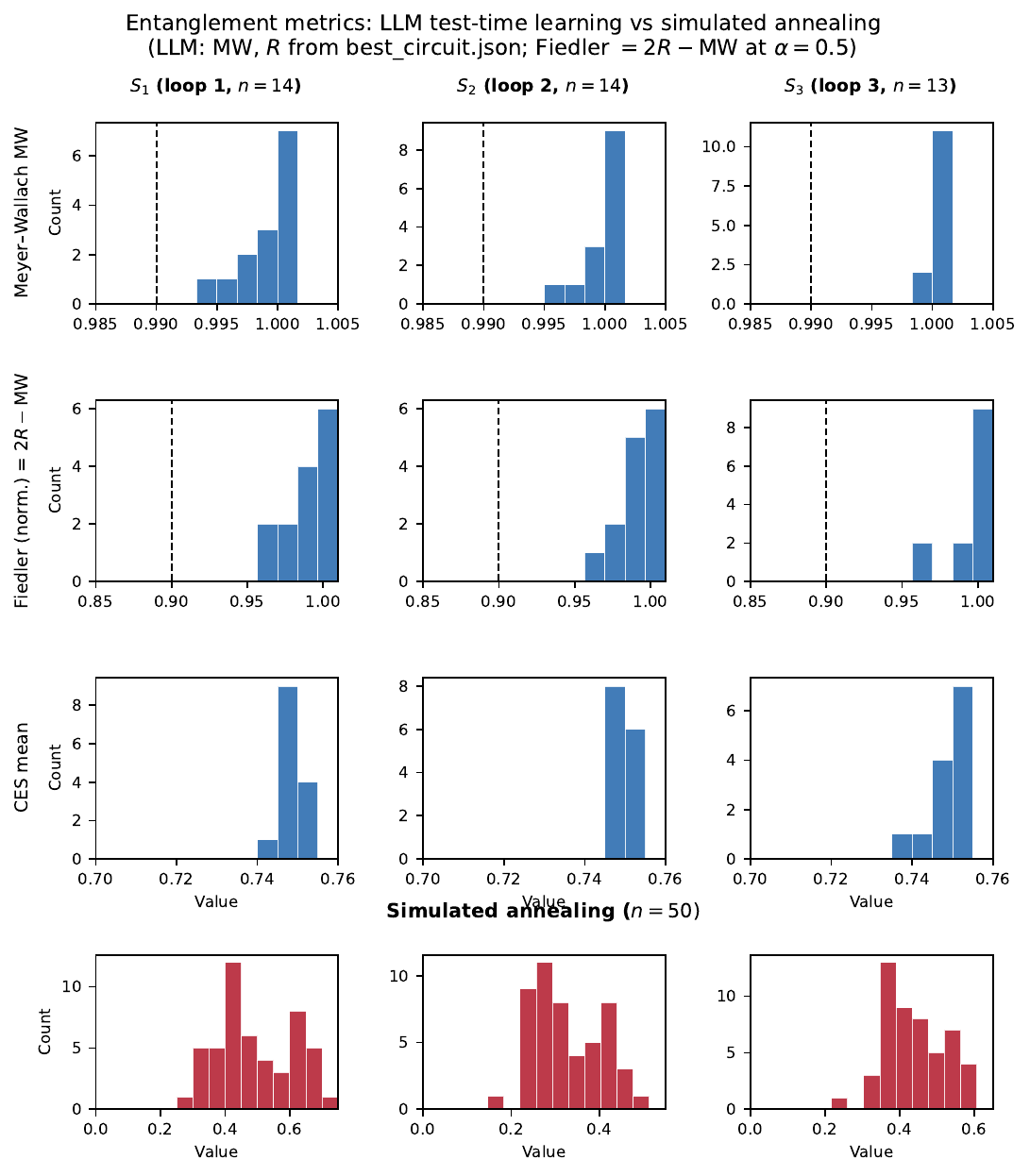}
\caption{Best circuits for set B. The first three rows show
$\MW$, $\FiedN$ and the mean pair entropy, respectively. Columns
group runs by the stage in which the best circuit first appeared
(14, 14 and 13 runs). For the language-model runs,
$\FiedN=2\CSL_{1/2}-\MW$ follows from the stored scores.
Dashed lines mark $\MW=0.99$ and $\FiedN=0.90$. The bottom row
shows the same three metrics from left to right for 50 simulated
annealing runs. Note the different horizontal scales.}
\label{fig:setB}
\end{figure}

Figures~\ref{fig:setA} and~\ref{fig:setB} separate the results by
the stage in which the winning circuit first appeared. In A, 17 of
39 winners first appeared in the last stage, compared with 13 of
41 in B. Seven winning circuits in A and eight in B used only
Hadamard and CNOT gates. These circuits prepare stabilizer states.

The implementation computes the displayed pair average over nonzero
edges. This agrees with Eq.~\eqref{eq:qbar2} for all retained
language-model circuits. For a circuit containing a pure pair, the
displayed average can exceed the all-pairs mean. We therefore base
the comparison with SA on the combined reward and $\MW$. No SA run
reached $\MW\ge0.99$ or $\CSL_{1/2}\ge0.9$.

\subsection{Intermediate scores}

A discrete search can jump over an interval of scores. We therefore
checked the full proposal histories for visits to $[0.6,0.9]$.
In A, 39 of 40 runs produced at least one circuit with $\CSL_{1/2}$
in this interval. In B, all 41 did. Requiring $\MW$, $\FiedN$ and
$\CSL_{1/2}$ to lie in the interval for the \emph{same} proposal
reduced the counts to 36 of 40 and 25 of 41, respectively.

These counts describe which circuits one could retrieve from the
search history. They do not measure the probability of reaching a
specific target within the interval. For example, the GHZ score of
$5/6$ falls inside it, but a circuit with that score need not prepare
a state close to GHZ.

\clearpage
\section{Discussion}

The clearest distinction between the two parts of the objective
appears near the top of the score range. All retained circuits had
$\MW\ge0.994$, yet only 32 of 80 met our purity threshold for every
pair. The two-qubit data thus distinguish circuits that look nearly
identical at the single-qubit level. To isolate the role of the graph, one could repeat the search
with $\MW$ alone and with $\FiedN$ replaced by $4\bar Q_2/3$.
Equation~\eqref{eq:trace} shows precisely what the second comparison
tests. It replaces the smallest of the $n-1$ eigenvalues by their
mean, with the same normalization.

The comparison with annealing concerns one schedule and a short
evaluation budget. It leaves open how the gap changes with longer
runs or different proposal rules. A useful next experiment would
hold the generator and angle alphabet fixed and independently vary
the replay rule, the scaled feedback and the ZX analyzer. Recording
each analyzer call would allow its contribution and cost to be
measured separately.

A separate question is whether high scores predict performance on a
given task. A GHZ state can attain Heisenberg scaling for an appropriate
phase generator~\cite{hyllus2012}, despite scoring below a product
of Bell pairs here. For a variational algorithm such as
QAOA~\cite{farhi2014}, one could compare approximation ratios at fixed
problem graph and gate count across several score intervals.
The present experiments establish access to those intervals. 
We also notice that this approach can be extended to sensing applications to be tested, potentially, in the same path of previous jobs \cite{Sensing-Ullah_2026}.

Finally, the generator currently chooses rotation angles from a short
list. We plan to let it select the gate sequence and then optimize the
continuous angles for each proposed sequence. Comparing this procedure
with the discrete search at a fixed total number of simulator calls
would quantify the trade-off between refining one circuit and exploring
new ones. Related approaches to molecular state preparation include
adaptive ansatz construction in ADAPT-VQE~\cite{AdaptVQE-Grimsley2019}
and global optimization of shallow circuits in DISCO-VQE~\cite{VQE-Burton2023}.

\appendix

\section{Estimating the objective from measurements}
\label{sec:shadows}

The simulations give direct access to every reduced density matrix.
On a device, only the purities are needed. For example, a SWAP test
on the same pair in two copies returns the antisymmetric outcome with
probability $E_{ij}/2$~\cite{ekert2002}. The same edge weight also
determines the second R\'enyi entropy $S_2(\rho_{ij})=-\log_2(1-E_{ij})$.
To estimate all edges from a common measurement record, we consider
random local Pauli measurements on one copy at a
time~\cite{elben2018,bridges2019,huang2020}.

For each repetition $r$, choose an independent, uniformly random
Pauli basis for each qubit. Let $U_k^{(r)}$ rotate that basis to the
computational basis and let $b_k^{(r)}$ be the observed bit. The
classical shadow snapshot
\begin{equation}
  \hat\rho^{(r)}=\bigotimes_{k=1}^n\Big(3\,U_k^{(r)\dagger}
  \ketbra{b_k^{(r)}}{b_k^{(r)}}U_k^{(r)}-\Id_2\Big)
  \label{eq:snapshot}
\end{equation}
has expectation $\rho$. For distinct shots $r$ and $r'$, independence
then gives $\mathbb E\Tr(\hat\rho_A^{(r)}\hat\rho_A^{(r')})=\Tr\rho_A^2$.
The overlap is $\prod_{k\in A}f_k(r,r^\prime)$, with
\begin{equation}
  f_k(r,r')=\begin{cases}
  5 & \text{same basis, same outcome},\\
  -4 & \text{same basis, different outcome},\\
  1/2 & \text{different bases}.
  \end{cases}
  \label{eq:kernel}
\end{equation}

Averaging over the ordered pairs of distinct shots gives
\begin{align}
 \hat P_A&=\frac{1}{M(M-1)}\sum_{r\ne r'}\prod_{k\in A} f_k(r,r'),\\
 \hat E_{ij}&=1-\hat P_{\{i,j\}},\qquad
 \widehat Q_{\rm MW}=2\left(1-\frac1n\sum_k\hat P_{\{k\}}\right).
\end{align}
We set $\hat E_{ii}=0$ and use the second eigenvalue of the estimated
Laplacian to compute the normalized connectivity and the score.
The purity estimates are unbiased. The eigenvalue, a nonlinear
function of these estimates, can be biased at finite sample size.
Appendix~\ref{sec:bound} bounds the simultaneous errors.

As a numerical check, 4000 simulated snapshots of a four-qubit GHZ
state gave single-qubit purities within 0.002 of $1/2$ and pair
entropies within 0.02 of $1/2$. This example illustrates the estimator
on a small system. It does not determine the shot count required to
resolve the $10^{-3}$ tolerance in our 20-qubit experiments.

For mixed states, noise can raise the score. The maximally mixed
register, for example, attains the largest possible value of both
terms despite being fully separable. The same measurement record can
also be used to estimate moments $p_m=\Tr[(\rho_{ij}^{T_i})^m]$.
A violation of $p_3\ge p_2^2$ witnesses entanglement between $i$ and
$j$~\cite{elben2020mixed}. This test asks a different question from
the pair-versus-rest entropy and can require additional shots to
resolve a small violation.
\section{Simultaneous error bound for local purities}
\label{sec:bound}
\begin{proposition}\label{prop:shots}
Let $\varepsilon>0$, $\delta\in(0,1)$ and $N_q=n(n+1)/2$. If
\begin{equation}
  \Big\lfloor\frac M2\Big\rfloor\ \ge\ \frac{45^2}{2\varepsilon^2}
  \ln\frac{2N_q}{\delta},
  \label{eq:Mbound}
\end{equation}
then, with probability at least $1-\delta$, simultaneously
$|\hat E_{ij}-E_{ij}|\le\varepsilon$ for all pairs,
$|\hat Q_{\mathrm{MW}}-\MW|\le2\varepsilon$,
$|\hat{\widetilde\lambda}_2-\FiedN|\le\tfrac83\varepsilon$, and
$|\widehat{\mathcal R}_\alpha-\CSL_\alpha|\le\big[2\alpha+\tfrac83(1-\alpha)\big]\varepsilon$.
\end{proposition}

\begin{proof}
Each estimated purity is a U-statistic of order two whose kernel is a
product of at most two factors from Eq.~\eqref{eq:kernel}, hence takes
values in $[-20,25]$. Hoeffding's inequality for
U-statistics~\cite{hoeffding1963} gives
$\Pr(|\hat\theta-\theta|\ge\varepsilon)\le
2\exp(-2\lfloor M/2\rfloor\varepsilon^2/45^2)$ for each of the $N_q$
purities, and a union bound yields the first claim, together with
$|\widehat{\Tr\rho_k^2}-\Tr\rho_k^2|\le\varepsilon$ for every $k$, hence the
bound on $\MW$. For the Fiedler value, Weyl's inequality gives
$|\lambda_2(\hat{\mathcal{L}})-\lambda_2(\mathcal{L})|\le
\|\hat{\mathcal{L}}-\mathcal{L}\|_2\le\max_i\sum_j|(\hat{\mathcal{L}}-\mathcal{L})_{ij}|
\le2(n-1)\varepsilon$; dividing by $0.75n$ gives the bound
$\tfrac83\varepsilon$. The last claim follows from Eq.~\eqref{eq:csl}.
\end{proof}

The logarithmic dependence on $N_q$ comes from the union bound.
The prefactor is large. For $n=20$, $\varepsilon=0.05$ and
$\delta=0.05$, Eq.~\eqref{eq:Mbound} gives a sufficient sample size
of about $7.32\times10^6$ shots. This conservative guarantee uses only
the range of the overlap kernel.

\bibliography{references_updated}
\end{document}